\documentclass[aps,prl,showpacs,preprintnumbers,amsmath,amssymb,twocolumn]{revtex4}

\usepackage{graphicx}
\usepackage{bm}
\usepackage{dcolumn}
\usepackage{float}

\begin{document}

\title{Photon-sphere circumference bounds black-hole orbital periods}

\author{Yan Peng$^{1,2}$\footnote{Corresponding author: yanpengphy@163.com}}
\author{Guohua Liu$^{1}$\footnote{Corresponding author: liuguohua1234@163.com}}
\affiliation{$^{1}$College of Mathematics and Physics, Xinjiang Agricultural University,
Urumqi 830052, P.R. China}
\affiliation{$^{2}$School of Mathematical Sciences, Qufu Normal University,
Qufu, Shandong 273165, P.R. China}


\begin{abstract}
Hod's mass bound $T_{\min}\geq4\pi M$ fails in supergravity and for static
black holes in classical matter, where $T_{\min}/M\to0$. The controlling
scale is the photon-sphere circumference $L_{\rm ph}$:
we prove $T_{\min}\geq L_{\rm ph}$ for Kerr--Newman,
and for G\"urses--G\"ursey rings with $\rho_{\rm m}(r_{\rm
ph})\geq0$, and recover the static bound $T_{\min}\geq\sqrt3L_{\rm ph}$ for single-function static spherical
black holes with $\rho_{\rm m}(r_{\rm ph})\geq0$. An exact geometric
criterion and numerical scans motivate the conjecture $T_{\min}\geq L_{\rm ph}$ under
the standard energy conditions. This bound needs no mass estimate, offering a
mass-independent timing--imaging test.
\end{abstract}

\maketitle

Light rings are among the sharpest probes of strong-field geometry: the Event
Horizon Telescope resolves horizon-scale emission rings and central brightness
depressions \cite{ehtm87,ehtsgra}, while timing quasi-periodicities have been
modeled in terms of motion near the innermost orbits \cite{aschenbach2004}.
Hod conjectured \cite{Hod1} that the minimum orbital period of a four-dimensional
black hole of ADM mass $M$ satisfies
\begin{equation}
T_{\min}\geq4\pi M ,
\end{equation}
with supporting evidence in Kerr and Kerr--Newman \cite{Hod1,peng1,peng2}. The
bound is not universal: counterexamples are known for dilatonic
($a_{\rm d}^{2}>1$) and STU black holes with fewer than two charges \cite{CGP2016}, whose photon-sphere
optical radius falls below $2M_{\rm ADM}$---equivalently $T_{\min}<4\pi M$ in
the static spherical case, Fermat's principle gives $T_{\min}=2\pi R_{\rm opt}$---while a general
asymptotically flat construction in \cite{peng0} shows that
the weak, null and strong energy conditions alone do
not yield a universal positive lower bound $T_{\min}\geq c_0 M$ with a
model-independent $c_0>0$; here we give explicit classical-matter profiles with
$T_{\min}/M\to0$.

Hod's bound $T_{\min}\geq2\sqrt3\,\pi r_{\rm ph}$ \cite{Hod1,Hod2013},
derived throughout the horizon-to-photon-sphere region from the weak
energy condition and $T^\mu{}_\mu=-\rho+p+2p_T\leq0$ \cite{Hod2013},
and its radius-form analogues \cite{CGP2016,YangLu2020,Walia2026}
(DEC/negative trace in optical-radius language; WEC+SEC outside the
outermost photon sphere; local conditions at the ring, respectively)
are equivalently statements about the photon-sphere circumference:
explicitly, our local-density version for the static
single-metric-function case with $\rho_{\rm m}(r_{\rm ph})\geq0$
reads $T_{\min}\geq\sqrt3\,L_{\rm ph}$.
We make this circumference form explicit and extend the analysis to rotating
equatorial spacetimes.

Here we show that the controlling variable is not the global mass $M$ but the
local circumference $L_{\rm ph}$ of the photon sphere.
Our central results are
\begin{equation}
T_{\min}\geq L_{\rm ph}
\end{equation}
within the classes treated below (Kerr--Newman; G\"urses--G\"ursey with
$\rho_{\rm m}(r_{\rm ph})\geq0$; static spherical with a single metric
function and $\rho_{\rm m}(r_{\rm ph})\geq0$).
Throughout, $\rho_{\rm m}$ is the density sourcing the
mass function: $\rho_{\rm m}\equiv\tilde m'/(4\pi r^{2})$ equals
$\tilde\epsilon/\kappa^{2}$ at the equator, where
$\tilde\epsilon=2r^{2}\tilde\rho^{-4}\,\tilde m'$ [with
$\tilde\rho^{2}=r^{2}+a^{2}\cos^{2}\theta$] is the energy density of the
total source $\tilde T_{\mu\nu}$ in the comoving local Lorentz frame
[Eqs.~(39) and (40) of \cite{Contreras2021}]; the coordinate Einstein density
$-G^{t}{}_{t}/(8\pi)$ differs from it by an $O(a^{2})$ term,
$a^{2}(2\tilde m'-r\tilde m'')/(8\pi r^{4})$ at the equator, cf.\ Eq.~(31) of
\cite{Contreras2021}. The density $\rho_{\rm m}$
protects the bound in these classes.

\section{Failure of the mass bound}

For static spherical black holes
$ds^{2}=-f\,dt^{2}+f^{-1}dr^{2}+r^{2}d\Omega^{2}$ with $f=1-2m(r)/r$ and
$m(\infty)=M$, the null circular-orbit period is $T(r)=2\pi r/\sqrt{f(r)}$,
minimized over all photon spheres,  with $r_{\rm ph}$ denoting the minimizing
one (the fastest photon sphere) satisfying $m'(r_{\rm ph})=\frac{3m(r_{\rm ph})}{r_{\rm ph}}-1$, where
\begin{align}
T_{\min}&=\frac{2\pi r_{\rm ph}}{\sqrt{f(r_{\rm ph})}},
~~~L_{\rm ph}=2\pi r_{\rm ph}.
\end{align}
More generally, for an equatorial photon ring we define
$L_{\rm ph}=2\pi\sqrt{g_{\phi\phi}}$, evaluated at that ring; this reduces to
$2\pi r_{\rm ph}$ in the static spherical case. Shrinking the horizon while diluting
the mass into a large-radius envelope
decouples $M$ from $L_{\rm ph}$.

The Jaffe profile \cite{jaffe,HHC} has
$m(r)=\frac{Mr}{r+a}$, $\rho_{\rm m}=\frac{Ma}{4\pi r^{2}(r+a)^{2}}>0$
with $a=2M-r_{\rm h}$ and obeying the weak, null, dominant and strong energy conditions throughout the
exterior, yet
\begin{align}
T_{\min}\sim4\pi\sqrt{2Mr_{\rm h}}\to0,
\end{align}
as $r_{\rm h}\to0$ and $M$ fixed.

Another single-function Hernquist-type toy model, motivated by
\cite{HHC,hernquist,halo}, has
$m(r)=M_{\rm h}+\frac{\varepsilon r^{2}}{(r+R)^{2}},
\rho_{\rm m}=\frac{\varepsilon R}{2\pi r(r+R)^{3}}>0$,
with $M=M_{\rm h}+\varepsilon$.
Here WEC, NEC and DEC hold, while the SEC is violated only for $r<R/2$.
For $M_{\rm h}=1$ and $(\varepsilon,R)=(10,30)$ one finds
\begin{align}
T_{\min}/(4\pi M)\simeq0.26,
\end{align}
falling to $2.6\times10^{-3}$ at
$(\varepsilon,R)=(1000,10^{6})$. Thus these matter profiles make
$T_{\min}/(4\pi M)$ smaller than 1, while $T_{\min}/L_{ph}$ stays above the bounds derived below.

\section{Local static bound}

Consider static spherical black holes with a single metric function
\begin{equation}
ds^{2}=-f\,dt^{2}+f^{-1}dr^{2}+r^{2}d\Omega^{2},
~f(r)=1-\frac{2m(r)}{r},
\end{equation}
for which the density sourcing the mass function is
$\rho_{\rm m}=m'/(4\pi r^{2})$. At the minimizing photon sphere
$r_{\rm ph}$, the circular-orbit condition $rf'-2f=0$ gives
$m'(r_{\rm ph})=\frac{3m(r_{\rm ph})}{r_{\rm ph}}-1$.
Thus $\rho_{\rm m}(r_{\rm ph})\geq0$ implies
$m(r_{\rm ph})/r_{\rm ph}\geq1/3$, hence $f(r_{\rm ph})\leq1/3$ and
\begin{equation}
\frac{T_{\min}}{L_{\rm ph}}=\frac{1}{\sqrt{f(r_{\rm ph})}}\geq\sqrt3
\end{equation}
with equality iff $\rho_{\rm m}(r_{\rm ph})=0$, as for Schwarzschild. A
measured $T_{min}/L_{ph}<\sqrt3$ would therefore certify negative ring density in this
class.

The two counterexamples of the Jaffe and
Hernquist models have $\rho_{\rm m}>0$ at the photon sphere and keep
$T_{min}/L_{ph}\geq\sqrt3$.
For the supergravity counterexamples \cite{CGP2016},
we numerically find $T_{\min}/L_{\rm ph}\geq\sqrt{3}$, in line with
the shadow bounds of \cite{YangLu2020,Walia2026}; the bound is saturated
in the Schwarzschild limit of each family.
The mechanism is local and exact. In the static single-function case the
photon condition $m'(r_{\rm ph})=3m(r_{\rm ph})/r_{\rm ph}-1$ gives
$f(r_{\rm ph})=\frac{1-2m'(r_{\rm ph})}{3}
=\frac{1-8\pi r_{\rm ph}^{2}\rho_{\rm m}(r_{\rm ph})}{3}$ and
\begin{align}
\frac{T_{\min}}{L_{\rm ph}}=\sqrt{\frac{3}{1-8\pi r_{\rm ph}^{2}\rho_{\rm m}(r_{\rm ph})}}.
\end{align}
Non-negative ring density thus yields $f(r_{\rm ph})\leq1/3$ and
$T_{\min}/L_{\rm ph}\geq\sqrt3$ directly---a local statement about the ring
density, not a global energy condition; increasing $\rho_{\rm m}(r_{\rm ph})$
raises $T_{\min}/L_{\rm ph}$, and $T_{\min}/L_{\rm ph}<\sqrt3$ is possible
only at negative ring density. Diluting the mass into a large-radius envelope
drives $T_{\min}/M$ to zero while $T_{\min}/L_{\rm ph}$ stays bounded below by
$\sqrt3$ (e.g.\ $1.83\to1.73$ for Hernquist halos); the Jaffe profile instead
gives $T_{\min}/L_{\rm ph}\sim\sqrt{2M/r_{\rm h}}\to\infty$ as
$r_{\rm h}\to0$, which is why the mass bound fails while the circumference
bound persists.

For the Kiselev family \cite{kiselev}
with $\omega=-2/3$,
$f(r)=1-\frac{2M}{r}-cr$ (i.e. $\rho_{\rm m}(r)=\frac{c}{4\pi r}$),
and $c=0.1$ (positive density) gives
$T_{\min}/L_{\rm ph}\simeq3.37$, $c=0$ (Schwarzschild) gives
$T_{\min}/L_{\rm ph}=\sqrt3$, $c=-0.1$ gives
$T_{\min}/L_{\rm ph}\simeq1.40$, $c=-0.5$
gives $T_{\min}/L_{\rm ph}=1$ exactly, and $c=-1.5$
gives $T_{\min}/L_{\rm ph}\simeq0.75$: growing
negative density depresses the
ratio continuously from above $\sqrt3$ through $1$.

\section{Rotating electrovacuum}

The no-hair theorem makes Kerr--Newman the most general stationary
electrovacuum black hole, so a bound valid for Kerr--Newman black
holes covers the entire classical family. Using no energy condition,
we prove that every Kerr--Newman black hole
satisfies $T_{\min}/L_{\rm ph}\geq1$. On the equator define
$\omega_{Z}=-\frac{g_{t\phi}}{g_{\phi\phi}},
\alpha=\sqrt{\omega_{Z}^{2}g_{\phi\phi}-g_{tt}},
\Omega_{+}=\omega_{Z}+\frac{\alpha}{\sqrt{g_{\phi\phi}}},
v=\omega_{Z}\sqrt{g_{\phi\phi}}$,
so that at the ring, since $T_{\min}=2\pi/\Omega_{+}$ and
$L_{\rm ph}=2\pi\sqrt{g_{\phi\phi}}$,
\begin{equation}
\frac{T_{\min}}{L_{\rm ph}}=\frac{1}{\Omega_{+}\sqrt{g_{\phi\phi}}}
=\frac{1}{\alpha+v}.
\label{eq:TLratio}
\end{equation}

For any $r\geq r_{\rm h}$, writing $N\equiv2Mr-Q^{2}$,
$D\equiv(r^{2}+a^{2})^{2}-a^{2}\Delta=r^{2}g_{\phi\phi}$,
and $v\equiv\frac{Na}{r\sqrt{D}}$ ($\leq1$ for $r\geq r_{\rm h}$, as shown
below), $1+g_{tt}=N/r^{2}$ on the equator, where
$N(r)\ge 2Mr_h-Q^2=r_h^2+a^2>0$ (using $\Delta(r_h)=0$) and
$D=r^4+a^2(r^2+N)>0$.
\begin{align}
&~~~~~~~~~\alpha+v\leq1\nonumber\\
&\iff 2v\leq1+g_{tt} &&\text{(square, $\alpha^{2}=v^{2}-g_{tt}$)},\nonumber\\
&\iff 4v^{2}\leq(1+g_{tt})^{2} &&\text{(non-negative)},\nonumber\\
&\iff 4N^{2}a^{2}/(r^{2}D)\leq N^{2}/r^{4} &&\text{(substitute)},\nonumber\\
&\iff D\geq4r^{2}a^{2} &&\text{(divide by $N^{2}/r^{4}>0$)}.\nonumber
\end{align}
Expanding $D-4r^{2}a^{2}$ with $\Delta=r^{2}+a^{2}-2Mr+Q^{2}$ gives the
quartic $P(r)=r^{4}-3a^{2}r^{2}+2Ma^{2}r-Q^{2}a^{2}$.

Writing $y=r_{\rm h}/M$, $x=a/M$, $q=Q/M$, the outer-horizon condition
$\Delta(r_{\rm h})=0$ gives $x^{2}+q^{2}=2y-y^{2}$, i.e.
$y=1+\sqrt{1-x^{2}-q^{2}}\in[1,2]$, hence $x^{2}\leq2y-y^{2}$.
Since $3y-1>0$ and $r\geq r_{\rm h}\geq M\geq a$, there are
\begin{align}
P(r_{\rm h})&=(r_{\rm h}^{2}-a^{2})^{2}\geq0,\nonumber\\
P'(r_{\rm h})&=2M^{3}\left[2y^{3}-x^{2}(3y-1)\right]\nonumber\\
&\geq2M^{3}y(5y-2)(y-1)\geq0,\nonumber\\
P''(r)&=12r^{2}-6a^{2}\geq6M^{2}>0.\nonumber
\end{align}
Convexity gives $P(r)\geq0$ for all $r\geq r_{\rm h}$; by the chain above,
$2v\leq1+g_{tt}=N/r^{2}\leq2M/r\leq2$, so $v\leq1$, and hence $\alpha+v\leq1$ and
\begin{equation}
\frac{T_{\min}}{L_{\rm ph}}\geq1
\end{equation}
at the ring. Equality means $P(r_{\rm ph})=0$; since
$P'>0$ on $(r_{\rm h},\infty)$, this forces $r_{\rm ph}=r_{\rm h}$ and
$P(r_{\rm h})=(r_{\rm h}^{2}-a^{2})^{2}=0$, hence $r_{\rm h}=a$, which with
the horizon relation and subextremality gives $a=M$, $Q=0$: extremal Kerr,
where $L_{\rm ph}=4\pi M$ and Hod's bound is recovered as its extremal
limit (Kerr has $L_{\rm ph}\in[4\pi M,6\pi M]$).

\begin{figure}[t]
\centering
\includegraphics[width=0.46\textwidth]{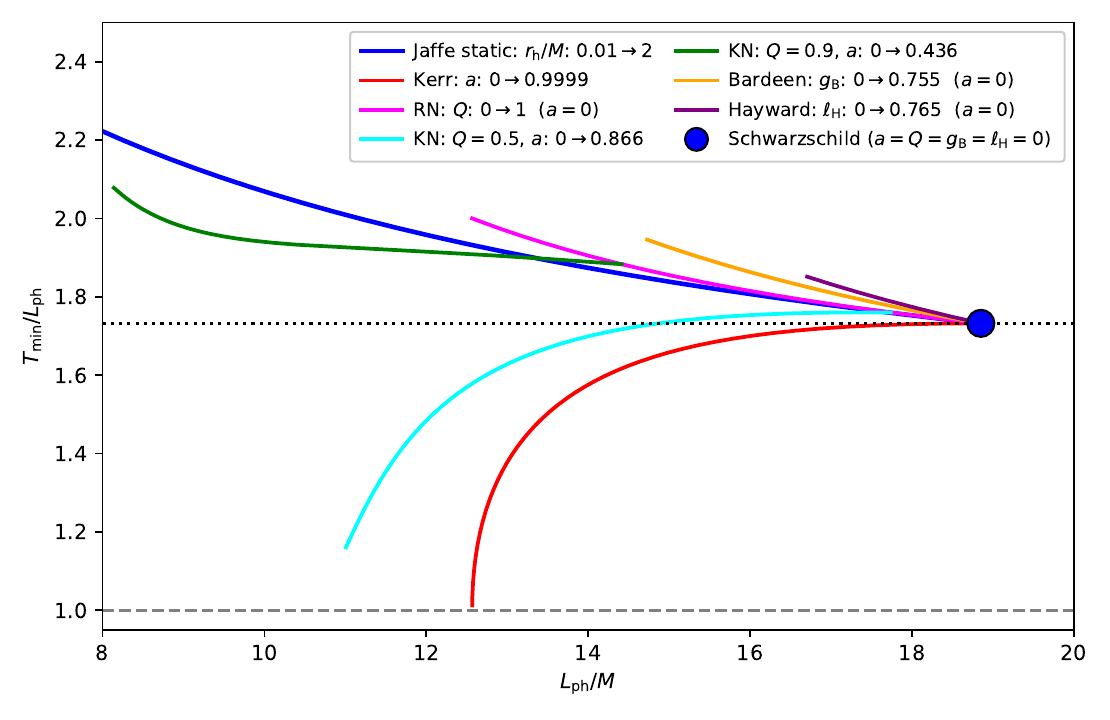}
\caption{$T_{\min}/L_{\rm ph}$ versus $L_{\rm ph}/M$;
dotted/dashed lines mark $\sqrt3$ and $1$.
Only exterior prograde rings ($r_{\rm ph}>r_{\rm h}$)
with non-negative density are shown.
Curves: RN $m=M-Q^2/(2r)$,
Bardeen~\cite{bardeen} $m=Mr^3/(r^2+g_B^2)^{3/2}$,
Hayward~\cite{hayward} $m=Mr^3/(r^3+2M\ell_H^2)$;
Jaffe and Kerr--Newman are defined in the text.}
\label{fig:c}
\end{figure}

Figure~\ref{fig:c} shows static families
(Jaffe~\cite{jaffe}, RN, Bardeen~\cite{bardeen},
Hayward~\cite{hayward})
staying at or above $T_{\min}/L_{\rm ph}=\sqrt3$
and approaching it at the Schwarzschild limit,
while Kerr/Kerr--Newman stay above $1$,
with Kerr touching $1$ only at extremality ($Q=0$);
all displayed rings have non-negative density.

\section{Rotating hairy black holes}

For metrics evading uniqueness, we consider the G\"urses--G\"ursey class
\cite{GG1975,Contreras2021}: the Kerr-form metric with a mass function
$\tilde m(r)$ in place of the constant mass. This wide family contains
Kerr, Kerr--Newman and many hairy rotating black holes, generated from
spherical seeds by gravitational decoupling \cite{Contreras2021}. Its
equatorial metric functions are
$g_{tt}=-\left(1-\frac{2\tilde m}{r}\right),
g_{t\phi}=-\frac{2a\tilde m}{r},
g_{\phi\phi}=\frac{(r^{2}+a^{2})^{2}-a^{2}\Delta}{r^{2}},
\Delta=r^{2}+a^{2}-2\tilde m r,$
and $\rho_{\rm m}=\frac{\tilde m'}{4\pi r^{2}}$.
Writing $\mu=\tilde m-r\tilde m',
\sigma=\sqrt{\mu/r}, t=\frac{a}{r}$,
the ring conditions give
\begin{equation}
\frac{2\tilde m}{r}=1-\sigma^{2}+2t\sigma,
\end{equation}
hence $\Delta(r_{\rm ph})=r^{2}(\sigma-t)^{2}$; on the prograde branch the
unsquared circular-orbit equation $\sqrt{\Delta}/r=\sigma-t$ shows that
$\sigma$ is real, so $\mu(r_{\rm ph})=r_{\rm ph}\sigma^{2}\geq0$ and
$\sigma\geq t$. The density condition becomes
$3\sigma^{2}-2t\sigma-1\leq0
\Longleftrightarrow
\sigma\leq \sigma_{\max}(t)=\frac{t+\sqrt{t^{2}+3}}{3}$.

Together with $\sigma\le\sigma_{\max}(t)$ this forces $t\le1$,
which implies $\sqrt{t^2+3}\le3-t$
(both sides are non-negative, and squaring reduces this to $t\le1$),
hence $\sigma_{\max}(t)\le1$.
The density bound also implies
$\tilde m(r_{\rm ph})/r_{\rm ph}\in[1/3,1]$.
On this branch the ring conditions give
\begin{equation}
\frac{T_{\min}}{L_{\rm ph}}=\frac{1}{\alpha+v}
=\frac{\sqrt{1+t\sigma}}{\sigma\sqrt{1+2t^{2}-t\sigma}},
\end{equation}
so that
\begin{equation}
(\sigma t-1)(\sigma^{2}-2\sigma t-1)\geq0 \ \Longleftrightarrow\frac{T_{\min}}{L_{\rm ph}}\geq1.
\end{equation}
The density bound $3\sigma^{2}-2t\sigma\leq1$ gives
$\sigma^{2}-2\sigma t-1=(3\sigma^{2}-2t\sigma-1)-2\sigma^{2}\leq-2\sigma^{2}<0$,
while $\sigma\leq \sigma_{\max}(t)\leq1$ and $t\leq1$ give $\sigma t\leq1$;
hence $(\sigma t-1)(\sigma^{2}-2\sigma t-1)\geq0$ and
\begin{equation}
\frac{T_{\min}}{L_{\rm ph}}\geq1,
\end{equation}
 with equality only at $\sigma=t=1$, i.e.\ the
extremal limit.

In the rotating G\"urses--G\"ursey class the same local protection is encoded
in $\sigma=\sqrt{(\tilde m-r\tilde m')/r}$ and $t=a/r$: the ring density
controls the bound, and the protection fails when the ring enters a
negative-density core. Here $\sigma$ encodes the ring density: the ring
conditions give
$3\sigma^{2}-2t\sigma-1=-8\pi r_{\rm ph}^{2}\rho_{\rm m}(r_{\rm ph})$,
so $\sigma$ decreases as $\rho_{\rm m}(r_{\rm ph})$ grows
($\rho_{\rm m}(r_{\rm ph})=0$ is $\sigma=\sigma_{\max}(t)$).
Differentiating the explicit ratio gives
\begin{align}
\frac{\partial}{\partial\sigma}\ln\frac{T_{\min}}{L_{\rm ph}}
&=\frac{t}{2}\left(\frac{1}{1+t\sigma}+\frac{1}{1+2t^{2}-t\sigma}\right)
-\frac{1}{\sigma}\nonumber\\
&\leq\frac{t(1+t^{2})}{1+t^{2}}-\frac{1}{\sigma}
=t-\frac{1}{\sigma}\leq0,\nonumber
\end{align}
where the first inequality uses
$(1+t\sigma)(1+2t^{2}-t\sigma)=1+t^{2}+t^{2}(1+2t\sigma-\sigma^{2})\geq1+t^{2}$,
since the density condition $3\sigma^{2}-2t\sigma\leq1$ gives
$\sigma^{2}-2t\sigma\leq1$; the last step uses
$\sigma\leq\sigma_{\max}(t)\leq1$ and $t\leq1$. Hence $\sigma$ controls the
bound: mass concentrated at the ring ($\tilde m'$ large, $\mu$ small,
$\sigma$ small) lengthens the coordinate period per unit proper
circumference, while a negative-density core ($\tilde m'<0$, inflating $\mu$
and $\sigma$) shortens it, and once $\sigma$ exceeds $\sigma_{\max}(t)$ the
protection is gone.

For the exponential-hair mass function
$\tilde m=\mathcal{M}-\frac{\alpha_{\rm h} r}{2}e^{-r/k}$ ($\mathcal{M}$
the total mass),
$\tilde m'=\frac{\alpha_{\rm h}}{2}\left(\frac{r}{k}-1\right)e^{-r/k}$
($k=\mathcal{M}-\ell_{0}/2$, $\ell_{0}=\alpha_{\rm h}\ell$; the scans below use
units $\mathcal{M}=1$, $\ell_0=0$)
\cite{Contreras2021}, vanishing at $r=k$; for its $a=0$ member
($f=1-2\tilde m/r$) the transition is exact:
$r_{\rm ph}=k\ \Longleftrightarrow\ \tilde m'(r_{\rm ph})=0
\ \Longleftrightarrow\ f(r_{\rm ph})=\tfrac13
\ \Longleftrightarrow\ \frac{T_{\min}}{L_{\rm ph}}=\sqrt3$.
Within the G\"urses--G\"ursey  class, Kerr spin $a$ moves the transition:
on the $(\alpha_{\rm h},a)$
plane, $(\alpha_{\rm h},a)=(4,0.350)$ and $(4,0.484)$ give
$T_{\min}/L_{\rm ph}\simeq1.19$ and $0.71$,
respectively. Every $T_{\min}/L_{\rm ph}<1$ state found in the scans has
$\rho_{\rm m}(r_{\rm ph})<0$.

\section{General criterion and conjecture}

In any stationary axisymmetric spacetime the equatorial metric
\begin{equation}
ds^{2}=-A\,dt^{2}-2B\,dt\,d\phi+\mathcal{C}\,d\phi^{2}+g_{rr}dr^{2}
+g_{\theta\theta}d\theta^{2}
\end{equation}
gives $\omega_{Z}=\frac{B}{\mathcal{C}},
\alpha=\frac{\sqrt{B^{2}+A\mathcal{C}}}{\sqrt{\mathcal{C}}},
v=\omega_{Z}\sqrt{\mathcal{C}}$, and
\begin{align}
\frac{T_{min}}{L_{ph}}=\frac{1}{\alpha+v}.
\end{align}

Defining $\xi=\partial_{t}+\mathcal{C}^{-1/2}\partial_{\phi}$, one finds
\begin{equation}
g(\xi,\xi)=g_{tt}+\frac{2g_{t\phi}}{\sqrt{\mathcal{C}}}+1
=1-A-\frac{2B}{\sqrt{\mathcal{C}}}.
\end{equation}
Since $\alpha+v=(\sqrt{B^{2}+A\mathcal{C}}+B)/\sqrt{\mathcal{C}}$, the condition
$\alpha+v\leq1$ requires $v=B/\sqrt{\mathcal{C}}\leq1$ and, under this
premise, is equivalent to $A+2B/\sqrt{\mathcal{C}}\leq1$. This gives the
exact geometric criterion
\begin{align}
T_{\min}/L_{\rm ph}\geq1\ &\Longleftrightarrow\ \alpha+v\leq1\nonumber\\
&\Longleftrightarrow\ \bigl[v\leq1\ \text{and}\ A+\tfrac{2B}{\sqrt{\mathcal{C}}}\leq1\bigr]
\nonumber\\
&\Longleftrightarrow\ \bigl[v\leq1\ \text{and}\ g(\xi,\xi)\geq0\bigr].
\end{align}
For $v\leq1$ this is a purely kinematic
statement: $T_{\min}/L_{\rm ph}<1$ means the photon ring has crossed
inside the light cylinder $g(\xi,\xi)=0$, independent of any matter condition.
Analytic results established in three distinct frameworks (static,
vacuum-rotating, and hairy-rotating)---together with the unified local
mechanism and the numerical scans motivate the following conjecture:
for general stationary axisymmetric black holes, non-negative comoving
energy density at the ring implies
\begin{equation}
\frac{T_{\min}}{L_{\rm ph}}\geq1.
\end{equation}
Explicit counterexamples \cite{newton} disprove the conjecture as stated:
non-negative comoving density at the fastest ring with
$T_{\min}/L_{\rm ph}\to0$ is possible once an independent lapse or dragging
is allowed, outside the classes proved above, while the conjecture under the
standard energy conditions remains open.
The rightmost equivalence requires $v\leq1$, which holds for
non-negative-density rings
(equality only at extremality);
negative-density G\"urses--G\"ursey rings can have $v>1$ (e.g.\ $1.36$ at
$\alpha_{\rm h}=4$, $\ell_{0}=0$, $a=0.484$), where
$g(\xi,\xi)=(1-v-\alpha)(1-v+\alpha)$ is positive with both factors
negative while $T_{\min}/L_{\rm ph}<1$: the light-cylinder sign ceases to diagnose the bound.

Since $T_{\min}/L_{\rm ph}$ needs no mass estimate, it is a joint
timing--imaging test.
For Sgr~A*, the EHT ring diameter $\theta_d=51.8\pm2.3\,\mu{\rm as}$
\cite{ehtsgra} (a proxy for the shadow) and the distance
$R_0=8277\pm9$\,pc \cite{gravity2022} give $D=\theta_d R_0$, hence
$L_{\rm ph}=\pi D/\sqrt3=(388\pm18)$\,s; the $692$\,s QPO
\cite{aschenbach2004}, if assigned to the photon ring, gives
$T_{\min}/L_{\rm ph}\simeq\dfrac{692\,{\rm s}}{388\,{\rm s}}\simeq1.78$,
which is consistent with the static bound $T_{\min}/L_{\rm ph}\geq\sqrt3\simeq1.73$
and a fortiori the rotating bound $\geq1$: Sgr~A* is consistent with a
non-negative-density static model. A robust ratio below $1$ would instead
exclude the entire no-hair electrovacuum family---so the object is hairy
or surrounded by matter---and, within the classes studied here, require
negative effective density at the ring.

\section{Conclusions}

The minimum orbital period is controlled not by the global ADM mass but by
the local photon-sphere circumference: Hod's mass bound fails for classical
matter, yet the period obeys $T_{\min}\geq L_{\rm ph}$ for every
Kerr--Newman black hole (proved with no energy condition; equality only for
extremal Kerr) and for G\"urses--G\"ursey hairy black holes with
non-negative effective density at the ring; in the G\"urses--G\"ursey
families scanned here, $T_{\min}/L_{\rm ph}<1$ occurs only at negative ring
density (exterior prograde rings).
For static spherical black holes and non-negative
$\rho_{\rm m}(r_{\rm ph})$, we recover $T_{\min}\geq\sqrt3\,L_{\rm ph}$,
the local period form of earlier static bounds.
The criterion
$T_{\min}\geq L_{\rm ph}\Leftrightarrow g(\xi,\xi)\geq0$ (where $v\leq1$,
as for non-negative-density rings), together with analytic and
numerical evidence, supports $T_{\min}\geq L_{\rm ph}$ in the proved classes;
the general local-density conjecture is disproved by explicit counterexamples
with an independent lapse or dragging \cite{newton}, while the conjecture
under the standard energy conditions remains open.
Being mass independent, a measured
$T_{\min}/L_{\rm ph}<1$ would falsify the Kerr--Newman prediction and,
within the classes studied here, require negative effective density at the
ring.

\begin{acknowledgments}
This work was supported by the Shandong Provincial Natural Science Foundation of
China under Grant No.~ZR2022MA074 and by Qufu Normal University under Grant No. xkjjc201906.
\end{acknowledgments}

\end{document}